\documentclass[preprint,12pt]{elsarticle}
\usepackage{amsmath,amssymb, booktabs, microtype}
\usepackage[locale=US]{siunitx}
\usepackage{threeparttable, nicefrac, graphicx}
\usepackage[colorlinks=true,allcolors=black]{hyperref}

\journal{Photoacoustics}
\begin{document}
\begin{frontmatter}

\title{Microstructured anthropomorphic skull phantoms for transcranial ultrasound}

\author{Saskia Menzer}
\author{Amelie Wüllner}
\author{Leonie Lentz}
\author{Jan Laufer}
\author{Thomas~Kirchner\corref{cor1}}

\cortext[cor1]{send correspondence to thomas.kirchner@physik.uni-halle.de}

\affiliation{organization={Medizinische Physik, Institut für Physik, Martin-Luther-Universität Halle-Wittenberg},
            addressline={Von-Danckelmann-Platz 3}, 
            city={Halle (Saale)},
            country={Germany}}

\begin{abstract} 

Ultrasound is strongly distorted and attenuated by human skull bone, which is a persistent challenge for transcranial ultrasound applications, specifically photoacoustic imaging (PAI) and focused ultrasound (FUS).
We designed and 3D-printed anthropomorphic skull phantoms based on a micro-CT of an \emph{ex vivo} human skull to evaluate attenuation and aberration effects such as defocusing of acoustic waves.
To mimic the highly porous microstructure of bone, phantoms were printed using fused deposition modelling (FDM) with filaments based on polylactide (PLA). This enables the fabrication of porous, water-permeable structures that are the primary source of acoustic aberration and attenuation in bone tissue.
To compensate for the low density and sound speed of PLA compared to bone, we investigated PLA filaments with mineral additives to increase acoustic impedance. 
We characterized the \emph{ex vivo} skull sample alongside sets of phantoms using broadband planar sources to measure acoustic power spectra and perform PAI.
The phantoms with acoustic properties most similar to those of human skull were fabricated using a high concentration of calcium carbonate and a high, dynamically adapted printing resolution. 
This protocol allows fast, reproducible fabrication of low-cost, stable, anthropomorphic skull phantoms, which accurately reproduce the intricate structure and mechanical properties of bone tissue.

\end{abstract}
\end{frontmatter}

\section{Introduction}

Acoustic attenuation and wavefront distortion introduced by cranial bone is one of the primary challenges for transcranial photoacoustic imaging (PAI) \cite{Huang.2012, Liang.2021}, resulting in reduced image resolution and contrast\,\cite{Na.2020}. This challenge extends to transcranial focused ultrasound (FUS) applications where, bone-induced aberration and attenuation lead to focal shift and decreased focal gain as well as skull heating \cite{kyriakou2015full, krokhmal2025comparative}.

Although functional photoacoustic brain imaging has been achieved through thin temporal bone\,\cite{RuiqingNi.2023} or post-hemicraniectomy cranial windows\,\cite{Rabut.2024}, penetrating thick, intact skull bone remains an ongoing challenge.
Recent work has demonstrated \emph{in vivo} transcranial PAI through thick bone, achieving non-invasive functional and volumetric vascular imaging of the cortex through an intact human skull\,\cite{newWang2026}. Due to its real-time, non-ionising nature, this approach shows significant potential for clinical application, as it could enable faster diagnosis than conventional X-ray computed tomography (CT) and magnetic resonance imaging (MRI)\,\cite{Yao.2014}.
This capability has promising clinical applications, especially for detecting and monitoring intracranial haemorrhage\,\cite{Yao.2014, Wang.2023}.

Thick cranial bone, such as the frontal bone limits ultrasound penetration to frequencies below $\sim2\,\textrm{MHz}$\,\cite{Kirchner.2023}. Replicating this high acoustic attenuation is key to developing skull-mimicking phantoms.
The porous microstructure in thick bone is especially relevant to the characteristic attenuation and aberration, due to reflections occurring at every bone interface. 

To match mechanical properties of bone, polymer sheets or shells can be used as simple phantoms\,\cite{Robertson.2017, Mitsuhashi.2017}. While acrylic reproduces some of the acoustic characteristics of bone, such as reflection and attenuation due to their elastic solid properties, they do not replicate its natural microstructure or material heterogeneity\,\cite{Poudel.2020}. The porous microstructure of the cancellous bone has been mimicked by embedding poppy seeds in an epoxy resin matrix\,\cite{Aggrawal.2025,SaintMartin.2025}. 
Stereolithography (SLA) resin printing was used to create an anatomically realistic skull phantom for transcranial ultrasound evaluation through the temporal acoustic window\,\cite{Leonov.2022}.
However, SLA printing prevents the creation of hollow structures without artificially added drainage holes to evacuate uncured resin from internal pores. Drainages hole networks would introduce additional voids without microstructure\,\cite{Xu.2024}.
In our preliminary work\,\cite{Linde2025}, an anthropomorphic phantom printed with fused deposition modelling (FDM) exhibited porous structures and water permeability, and the use of vacuum degassing in a water tank reliably filled these porous regions. 
To better approximate the acoustic properties of natural bone, pores should be filled with water or a soft-tissue-mimicking material. 
However the material properties (low acoustic impedance) of pure PLA resulted in acoustical attenuation that was significantly lower than that of bone.


In this study, we developed a method for fabricating skull-mimicking anthropomorphic phantoms with FDM 3D-printing. 
We characterized the mechanical properties of printing PLA filaments mineral additives and compared them to the properties of skull bone.
Adaptive printing with high spatial resolution was applied for mimic porous microstructures despite a larger nozzle diameter required by the printing material.
We evaluated the resulting phantoms and used acoustic transmission measurements and PAI experiments, comparing the results with these obtained on \emph{ex vivo} human skull.

\section{Materials and methods} \label{sec:material_methods}
\subsection{Phantom fabrication}
The fabricated phantoms are 3D-printed replica of a section of an \emph{ex vivo} human skull. To produce them, one needs to:
\begin{enumerate}
    \item[(1)] Create a mesh surface model from a bone segmentation based on a micro-CT data set of a human skull.
    \item[(2)] Create a print path from the mesh, preserving fine detail. 
    \item[(3)] Print with material of appropriate acoustic properties.
\end{enumerate}

\begin{figure}[bht]
    \centering    \includegraphics{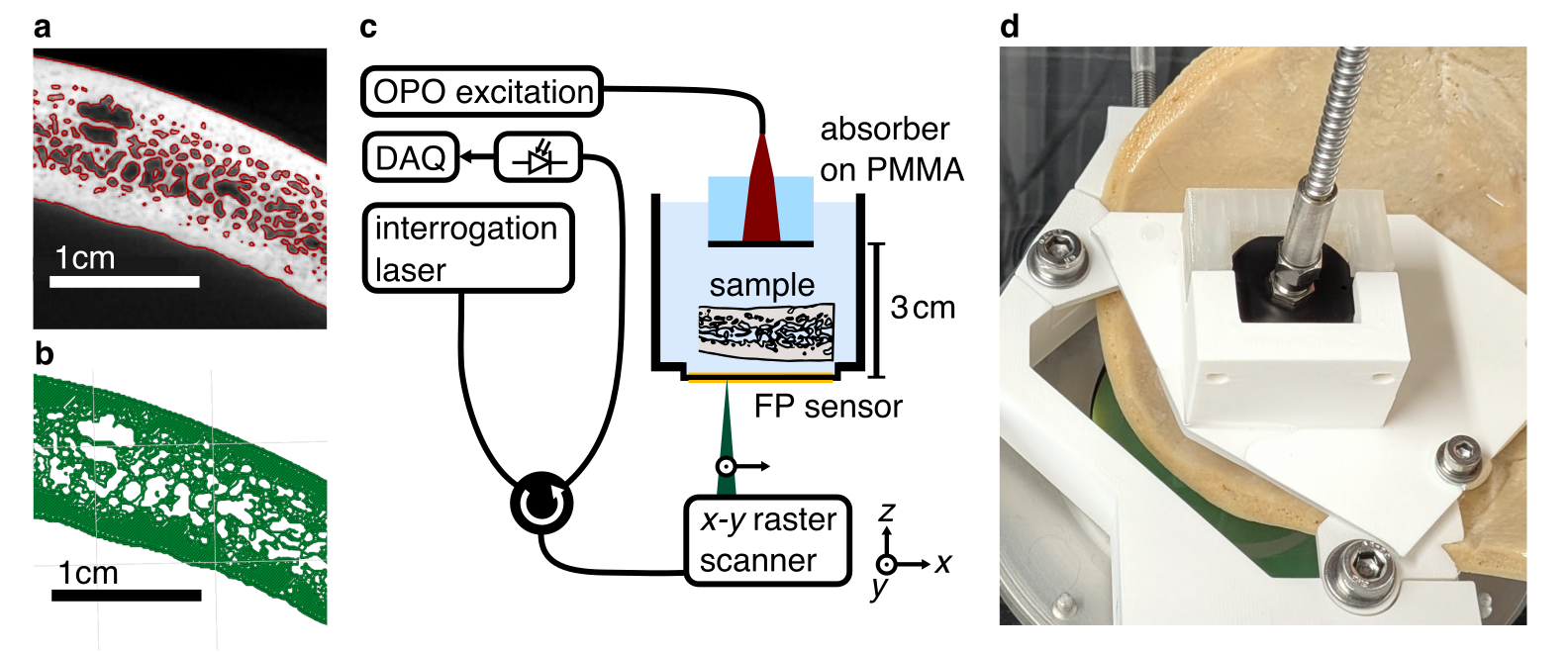}
    \caption[Phantom setup]{\textbf{a} Example image slice from the micro-CT with the mesh boundary based on the bone segmentation in red and \textbf{b} example print path for the same image slice. \textbf{c} PA imaging setup in transmission through \emph{ex vivo} human skull and skull phantoms. The planar PA source consists of a coated acrylic glass block illuminated by a optical parametric oscillator (OPO) excitation laser. The generated PA wavefronts propagate through a region of the printed or \emph{ex vivo} samples and are measured using a planar Fabry-Pérot (FP) sensor, raster-scanned by an interrogation laser. \textbf{d} Sample mount holding the \emph{ex vivo} skull sample during photoacoustic (PA) imaging for characterization.
    }\label{fig:skullseg}
\end{figure}

We created the mesh surface model from a section of the right frontal cranial bone (diameter $\sim \SI{7}{cm}$, see \hyperref[sec:dataavailability]{Data availibility} for mesh file) using an X-ray micro-CT data set\,\cite{Kirchner.2022}. The data was obtained from a skull of a 70-year-old male body donor. This skull was used at the exact same position (at position \emph{F4} in terms of the 10–20 system for clinical EEG) for the subsequent PA measurements. 
The Medical Imaging Interaction Toolkit (MITK)\,\cite{Wolf.2005} was used for image processing and creation of the mesh surface model. Example slices of the micro-CT image and the corresponding mesh surface section are shown in \autoref{fig:skullseg}a.

Thick skull bone, like the frontal cranial bone has an approximate thickness of 6 to \SI{9}{\milli\meter}\,\cite{Alexander.2019,Auperrin.2014}. It is composed of an outer and inner layer of solid cortical bone separated by a cancellous bone layer which accounts for \SI{54(15)}{\percent} of the skull\,\cite{Alexander.2019}.

We have previously found\,\cite{Linde2025} that a high resolution of \SI{0.2}{\milli\metre} is necessary to print walls separating porous structures in cancellous bone -- these have a thickness of approximately 0.1 to 0.3\,mm\,\cite{Alexander.2019}.
For previous phantom fabrication, we used common 3D printing filaments based on PLA\,\cite{Linde2025}. Pure PLA has a lower density and speed of sound compared to skull bone (see \autoref{tab:material_properties}). We therefore investigated filament additives as small particles in the polymer scaffold in order to improve the match of acoustic impedance.
Calcium carbonate (CaCO$_3$) and concrete substitute for hydroxyapatite (Ca$_5$(PO$_4$)$_3$(OH)), the main mineral compound in bone\,\cite{SaintMartin.2025}.
The selected commercially available filaments with additives are \emph{Matte PLA} (Bambu Lab, Shenzhen, China) with a CaCO$_3$ content of $8-15\%$ by weight, \emph{Calcium Carbonate PLA} (Protopasta, USA) with $60\%$ CaCO$_3$ by weight, and \emph{StoneFil PLA (Concrete)} (Formfutura BV, Nijmegen, Netherlands) with $50\%$ concrete powder by weight. 

However, using higher concentrations of abrasive additives causes clogging in fine, i.e.~0.2\,mm nozzles. Printing with these additives was not feasible, as the nozzle became obstructed during printing. This limited us to a nozzle size of \SI{0.4}{\milli\meter}. To further reduce the risk of clogging the nozzle, the brittle filaments were stored at 30\% humidity and dried for 24\,hours before printing. Phantoms were printed one-by-one at reduced speeds, resulting in a print time of $\sim 9$\,hours per phantom. 

\begin{figure}[bht]
    \centering    \includegraphics{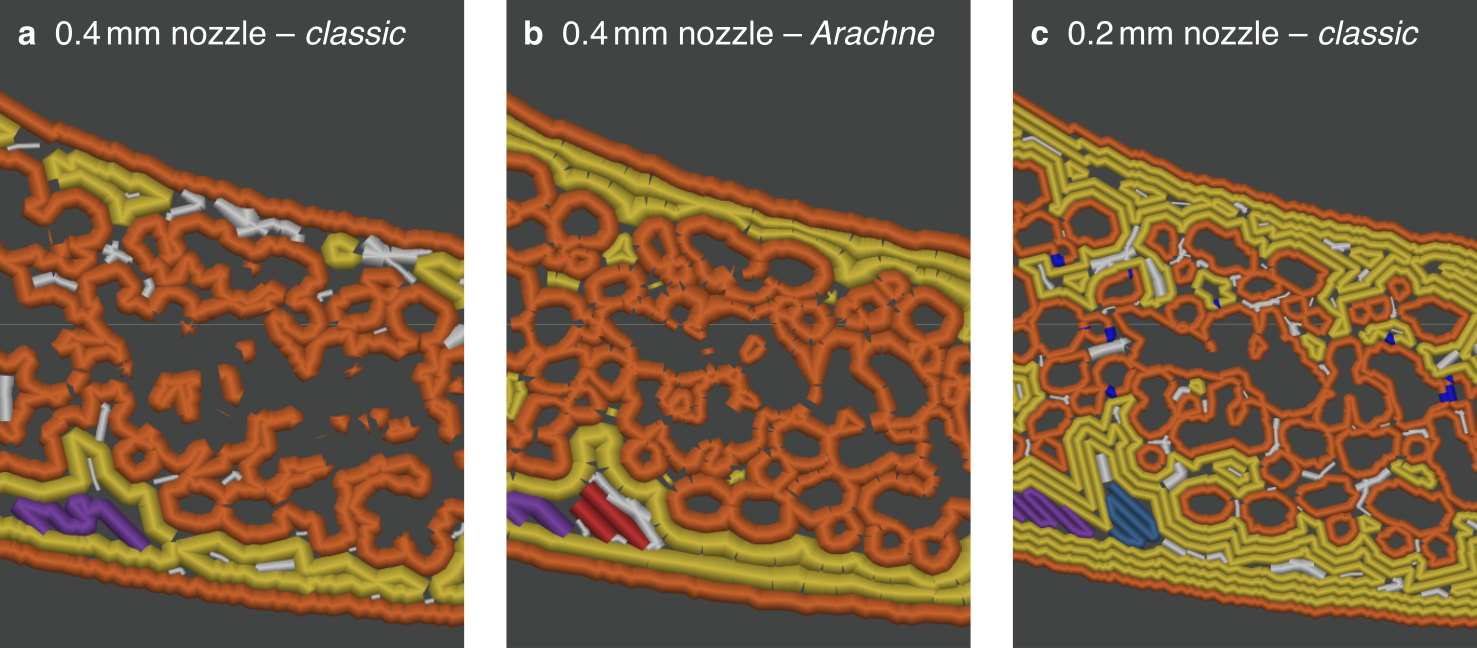}
    \caption[Arachne explainer]{Comparison between 3D-print paths generated for a 0.4\,mm nozzle diameter using, \textbf{a} the \emph{classic} wall generation algorithm with no variable line width, and \textbf{b} the \emph{Arachne} wall generation algorithm\,\cite{kuipers2020framework} with variable line width as used for all phantoms. \textbf{c}~uses a 0.2\,mm nozzle diameter instead -- while this also allows for finer detail it is not practically feasible to print with this nozzle when using most mineral additives.}\label{fig:arachne}
\end{figure}

To compensate for the decrease in resolution, the \emph{Arachne} wall generation algorithm\,\cite{kuipers2020framework} was applied. The algorithm enables variable feature size and wall thickness. Despite a larger 0.4\,mm nozzle we were able to print the finer detailed porous structures (see \autoref{fig:arachne}). The minimum wall width was set to 0.2\,mm and the minimum feature size to 0.1\,mm -- in accordance with the actual porous morphology of skull bone\,\cite{Alexander.2019}. To mimic solid cortical bone, the infill density was generally set to \SI{100}{\percent}. All print parameters, such as the specified line (or wall) width, were verified using the automatic calibration of the printer.

The print paths were prepared using the slicing software Bambu Studio (Bambu Lab, Shenzhen, China) and printed using an commercial printer (Bambu X1 Carbon, Bambu Lab, Shenzhen, China). An example of one slice from the resulting print path is shown in \autoref{fig:skullseg}b.
To provide an easily replicable protocol, we optimized the print settings aiming for the highest feasible resolution while keeping the number of failed prints below $50\%$ (defined as an incomplete print due to nozzle clogging). 
Full slice settings can be found in the \hyperref[sec:dataavailability]{Data availibility} section. 

We fabricated three identical phantoms from each material, i.e., \emph{Concrete PLA} and \emph{CaCO$_3$ PLA} in addition to \emph{Matte PLA} with the same geometry compared to the \emph{ex vivo} skull sample. 

\subsection{Acoustic properties}
To better replicate the mechanical properties of skull bone, PLA-based filaments containing heavier mineral additives were characterized.
The longitudinal speed of sound $c$ was measured at $\SI{2}{MHz}$ (fractional bandwidth of $\pm\sim60\%$) in angle-dependent transmission through solid printed PLA blocks (100\% infill density) with a thickness of 1\,cm. The blocks were submerged in deionized water and degassed for 24\,hours prior to the speed of sound measurements to filled residual porosity. To evaluate long-term stability the process was repeated.

\subsection{Evaluation of material microstructure}
To evaluate the internal microstructure of the phantoms, specifically their porosity, one skull sample per set underwent cryo-fracturing. The fractured surface was coated with a \qty{\sim 10}{\nm} gold layer and imaged with a scanning electron microscope (SEM) (JSM-IT 100, JEOL, Tokyo, Japan) at $19\times$ and $370\times$ magnification. The acceleration voltage was set to $14.0$\,kV.

\subsection{Photoacoustic transmission measurements and imaging} \label{subsec:measuring_phantoms}

To assess the acoustic properties of the phantoms we performed ultrasound transmission measurements using a broadband PA source and an optical sensor. As illustrated in \autoref{fig:skullseg}c, a layer of black acrylic paint on a PMMA substrate was illuminated by the output of a Nd:YAG-pumped optical parametric oscillator (OPO) excitation laser ($\sim$\SI{5}{\nano\second}, PRF\,=\,\SI{100}{\hertz}, PhotoSonos-X100, Ekspla, Lithuania), thus acting as planar acoustic source. The excitation wavelength was set to \SI{720}{\nano\meter} to avoid non-target absorption (e.g. in water).  
The fiber-coupled output of the excitation laser was attenuated to a pulse energy of \SI{2}{\milli\joule} and the spot diameter at the absorber was $\sim$ \SI{12}{\milli\meter}.
The PA source was positioned on the same acoustic axis as the planar Fabry-Pérot (FP) sensor, at a distance of \SI{30}{\milli\metre}. The sensor has a near-uniform frequency response from DC to \SI{36}{\mega\hertz} (\SI{-3}{dB})\,\cite{Buchmann.2017}.
Emitted PA wave fronts were recorded after propagating through either an \emph{ex vivo} human skull or a phantom sample. We ensured that the sample and acoustic source positioning relative to the FP detector stayed fixed using a 3D printed negatives of our samples (see \autoref{fig:skullseg}c\&d) -- aiming for a repeatable positioning accurate to $\leq\SI{1}{mm}$.
 
To compare the acoustic power spectra of the insertion losses in all samples (skull phantoms, \emph{ex vivo} human skull), a FP raster scanning tomograph setup\,\cite{Zhang.2008,Buchmann.2017} for broadband raw PA transmission measurements is used. 
Tomographic data sets for all phantoms, the \emph{ex vivo} skull and an empty water tank as reference were acquired by raster scanning the interrogation beam focus (active element size of $\SI{60}{\micro\meter}$) across a $\SI{18}{\milli\meter} \times \SI{18}{\milli\meter}$ detection aperture in \SI{0.1}{\milli\meter} steps using galvanometer mirrors (GVS012, Thorlabs).

To allow a qualitative comparison of acoustic aberration, PA images were reconstructed using the standard time reversal algorithm from the k-Wave toolbox\,\cite{Treeby.2010} assuming an average speed of sound of \SI{1482}{\metre\per\second} for a water temperature between 20 to \SI{22}{\celsius}. The speed of sound was constant for all reconstructions to enable a direct comparison.
From each of the recorded PA raw waveforms, we took 400 waveforms sampled over the central area of $\SI{2}{mm}\times\SI{2}{mm}$ on the FP detector and performed Fourier transforms to obtain acoustic power spectra. 


\section{Results and discussion} \label{sec:results_discussion}
\subsection{Acoustic properties of printing materials and skull}

\begin{table}[b]
    \centering
    \small
    \caption{Acoustic properties of human skull bone\,\cite{Auperrin.2014, Pichardo.2011, marquet2009non, Clarke2008}  compared to measured acoustic properties of PLA-based filaments with varying mineral additives (\emph{Matte PLA}, \emph{CaCO$_3$ PLA}, \emph{Concrete PLA}). Listed values were measured after 24\,h vacuum degassing in deionized water. Note that the speed of sound $c$ for \emph{Concrete PLA} decreased during submersion from \SI{2869}{\meter\per\second} (before) to \SI{2173}{\meter\per\second} (after 48\,h). The speed of sound of the other materials was stable over the same time frame.}
    \label{tab:material_properties}
    \vspace{4pt}
    \begin{tabular}{l|llll}
             & Cranial bone & \emph{Matte PLA} & \emph{CaCO$_3$ PLA} & \emph{Concrete PLA}\\
        \midrule
            Mineral & Ca$_5$(PO$_4$)$_3$(OH) & CaCO$_3$ &  CaCO$_3$ & Concrete\\
            by dry weight & 50--70\% & 8--15\% & 60\% & 50\% \\
            $\rho$ [$\nicefrac{g}{cm^3}$] & 1.7 to 2.0 & 1.27 $\pm$ 0.03 & 1.5 & 1.7 \\
            $c$ [m/s] & 2050 to 2820 & 2218 $\pm$ 107 & 2356 $\pm$ 126 & 2304 $\pm$ 119\\
    \end{tabular}
\end{table}

\autoref{tab:material_properties} lists mechanical properties of the PLA-based filaments with additives and those of cranial bone.
The reported speed of sound in human cranial bone tissue ranges from 2050 to \SI{2820}{\meter\per\second}\,\cite{Pichardo.2011,white2006longitudinal}. This large variance in the literature is explained by anatomical differences in bone density and porosity, variation in the measurement location, and in the measurement protocols (mainly acoustic frequency). Detailed mapping of cortical skull bone shows an even larger variation in bone density and variability between bones. Local maxima in speed of sound reach up to\,\cite{marquet2009non} and exceed\,\cite{marsac2017ex} $\sim\SI{3100}{\meter\per\second}$. White \emph{et al.}~measured $\SI{2820 \pm 40}{\meter\per\second}$ at $\SI{1}{\mega\hertz}$, on idealized, flat samples\,\cite{white2006longitudinal}, measurements by Pichardo \emph{et al.}, $\SI{2327 \pm 90}{\meter\per\second}$ for cortical bone at $\SI{2}{\mega\hertz}$, reflect more realistic conditions by accounting for natural skull curvature and uneven thicknesses\,\cite{Pichardo.2011}. Therefore, this values serve as the reference for the 3D-printed phantoms.

We measured speed of sound in water-saturated PLA-based composites, which ranges from $2218\pm\SI{107}{\meter\per\second}$ for \emph{Matte PLA}, to $2356\pm\SI{126}{\meter\per\second}$ for \emph{CaCO$_3$ PLA}. This is similar to the speed of sound reported for solid cortical bone, which the solid material should replicate. Filaments with metallic additives were not selected as they were too dense and are strong optical absorbers and therefore not suitable for PAI.

Previous phantoms\,\cite{Linde2025} fabricated with \emph{Matte PLA} have shown that printing parameters for optimal acoustic attenuation should aim a high print resolution -- using a small nozzle diameter of 0.2\,mm, and a layer height of 0.1\,mm. However, printing abrasive additives required a larger nozzle diameter.
Using a standard nozzle diameter of 0.4\,mm, and the previously used \emph{Matte PLA}, we achieved similar results by applying adaptive line thickness down to 0.1\,mm, and a layer height of 0.12\,mm -- a compromise between print detail and printability. We were able to print abrasive phantom materials with less than $\sim50\%$ failed prints.
\begin{figure*}[h!]
    \centering
    \includegraphics{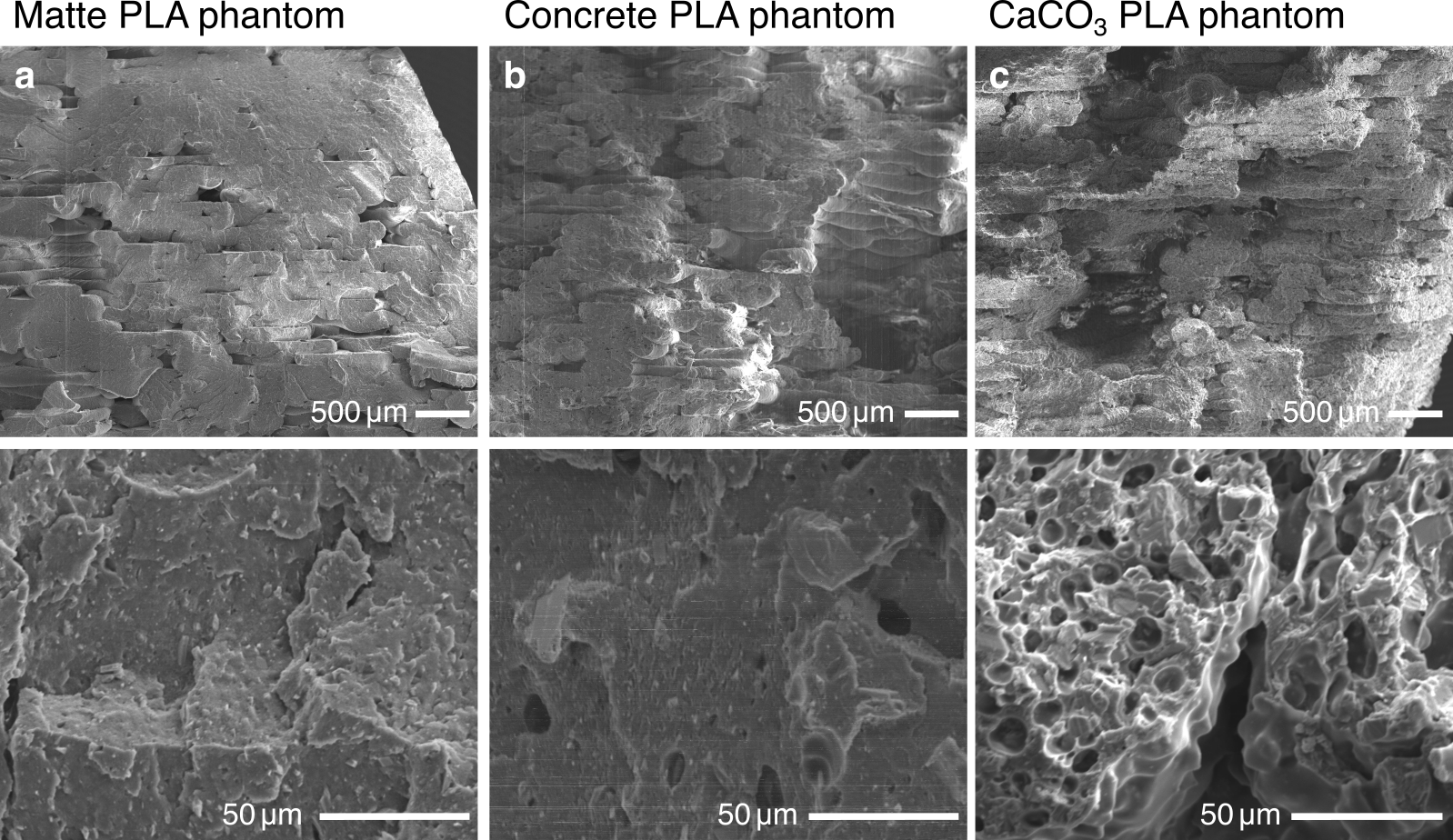}
    \caption{Scanning Electron Microscopy (SEM) images at 19x magnification of cryo-fractured \textbf{a} \emph{Matte PLA}. \textbf{b} \emph{Concrete PLA}. \textbf{c} \emph{CaCO$_3$ PLA}. Bottom row: close-ups of breaking edge at 370x magnification, showing microstructure and mineral inclusions (1 to \SI{10}{\micro\meter}).}    
    \label{fig:sem}
\end{figure*}

SEM images of the edges of cryo-fractured phantom samples are shown in \autoref{fig:sem}. The \emph{Matte PLA} phantom shows flat breaking edges and small mineral inclusions. By contrast, the \emph{Concrete PLA} phantom contains larger heterogeneous inclusions, with the \emph{CaCO$_3$ PLA} phantom exhibiting a highly porous structure with mineral inclusions, mimicking the microstructure of human skull.

\subsection{Photoacoustic transmission measurements}
The transmission experiments were performed as described in \autoref{subsec:measuring_phantoms}, once for each printed phantom and three times for the identical position on the skull sample. The measurement is also repeated three times in the water tank without skull, for reference.

\begin{figure}[t!]
    \includegraphics{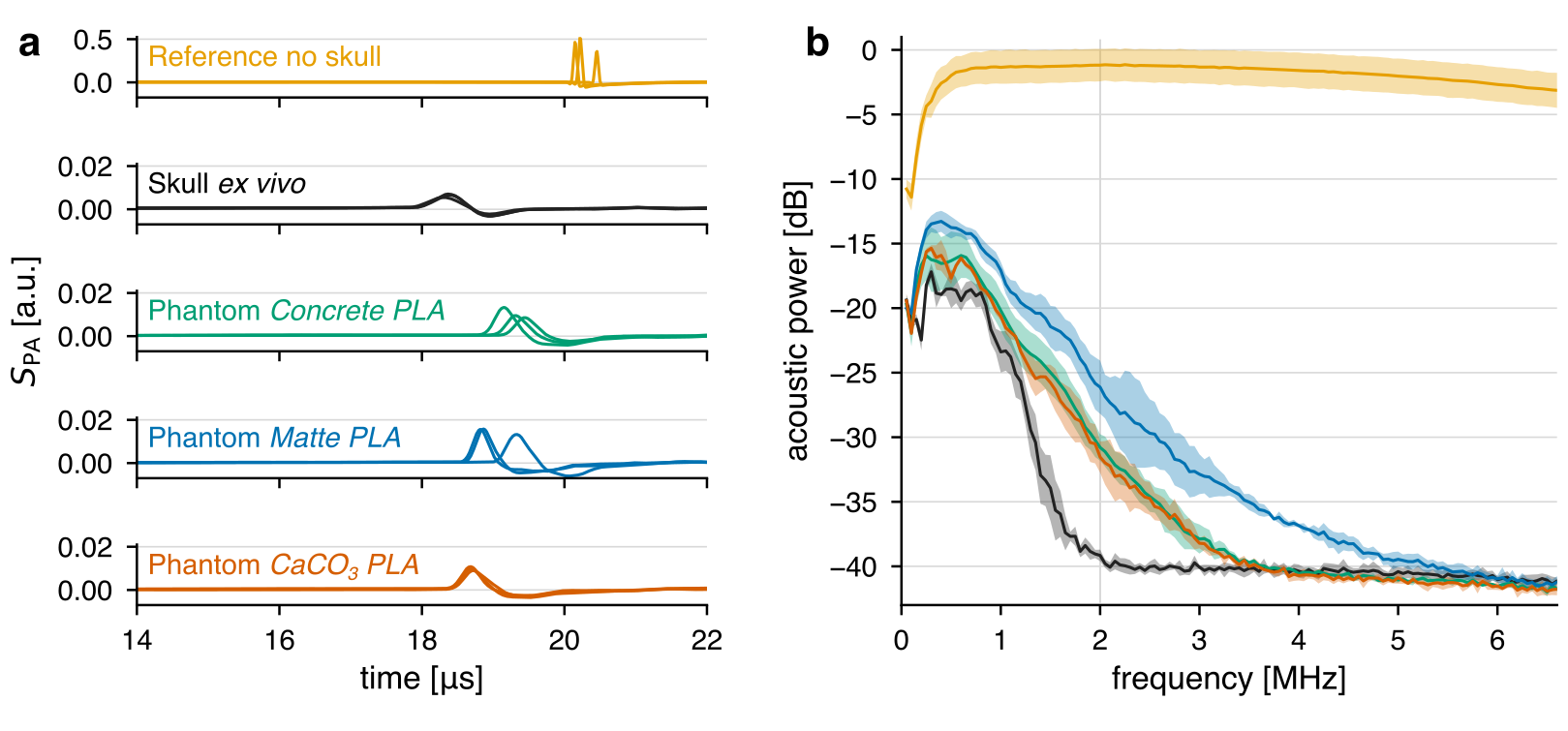}
    \caption{\textbf{a} Average PA waveforms for three separate experiments, each measured over $2\times2$\,mm of a planar FP sensor on the acoustic axis. The different arrival times of the individual acoustic transients correspond to positioning errors of less than \SI{1}{\milli\meter}; \textbf{b} Corresponding acoustic power spectra -- discrete Fourier transforms of (a) -- averaged over three measurements, shaded regions are the standard deviations.}
    \label{fig:main_results}
\end{figure}

The averaged PA waveforms for each sample and corresponding acoustic power spectra are shown in \autoref{fig:main_results}.
The transmitted acoustic power spectra for the \emph{Matte PLA} phantoms matched previous results\,\cite{Linde2025}, which were obtained on phantoms printed with a nozzle diameter of 0.2\,mm and a layer height of 0.1\,mm.
The phantom samples show a strong, frequency-dependent acoustic attenuation of 11 to \SI{13}{\decibel} at \SI{0.5}{MHz} and 25 to \SI{30}{\decibel} at \SI{2}{MHz}, compared to signal attenuation by the \emph{ex vivo} skull sample of \SI{16}{\decibel} at \SI{0.5}{MHz} and reaching \SI{40}{\decibel} at \SI{2}{MHz}.
Mineral additives improve the attenuation of the phantoms by shifting the cut-off frequency close to real skull bone. Compared to the \emph{Matte PLA} phantoms, the transmission values measured for the phantoms with heavy additives are approximately \SI{3}{\decibel} lower across all evaluated frequencies, thereby matching the acoustic attenuation of cranial bone more closely.

\begin{figure*}[h!]
    \centering
    \includegraphics{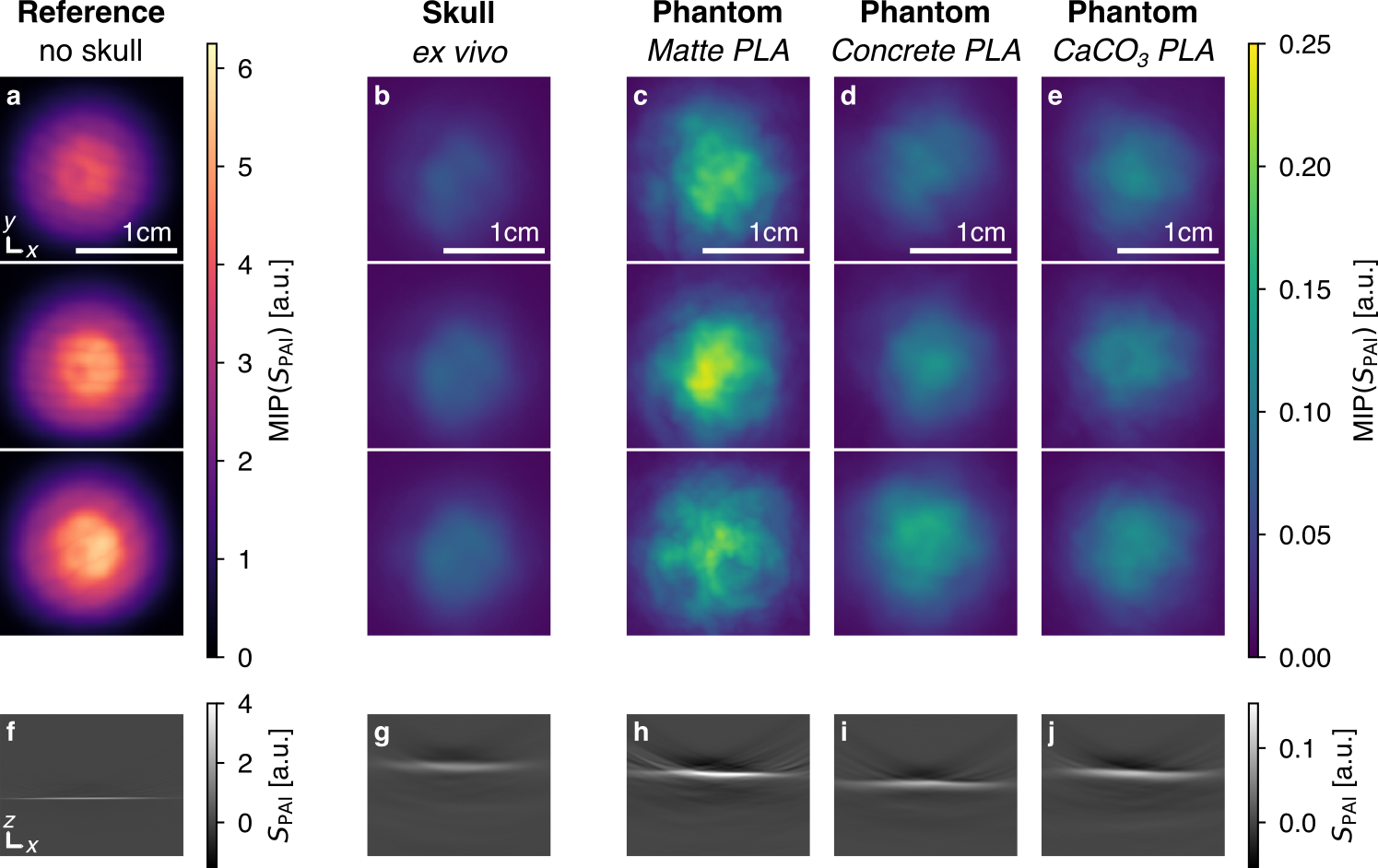}
    \caption{PA imaging of a planar acoustic source generated by projecting a collimated laser spot onto a layer of black acrylic paint. (\textbf{a}-\textbf{e}) maximum intensity projections (MIP) along the depth axis of the reconstructed PA images. (\textbf{f}-\textbf{j}) Selected longitudinal slices at the centered point of MIP. All figures are shown in a linear color scale. (\textbf{a\&f}) shows the reconstructed reference PA images through water without skull, (\textbf{b\&g}) through \emph{ex vivo} frontal cranial bone, (\textbf{c,d,e\,\&\,h,i,j}) through the skull phantoms.}
    \label{fig:MIP}
\end{figure*}

To assess skull-(phantom)-induced aberration qualitatively, we employed the raster scanner as a PA tomograph, imaging the planar PA source through water, the phantoms, and the \emph{ex vivo} human skull sample. The reconstructed images are shown in \autoref{fig:MIP} as $(\vec{x}\times \vec{y})$ maximum intensity projections (MIP) (a-e) and slices in the centre of these volumes (f-j). A qualitative comparison of PAI measured through the skull bone shows similar structural aberration and attenuation compared to images acquired through skull phantoms.

While the \emph{Concrete PLA} filament with its high acoustic impedance was promising initially, it was not stable over time -- starting to deteriorate and partially dissolve even after several hours in water, making it much less suitable as a phantom material.
Furthermore, with its light-grey appearance, the \emph{Concrete PLA} phantom exhibits a higher near-infrared optical absorption than \emph{CaCO$_3$ PLA} and bone, and will generate undesired PA signals.

\section{Conclusion}
We designed and fabricated a 3D-printed anthropomorphic skull phantom with an acoustic attenuation and aberration similar to skull. 
The phantom mimics the acoustic propagation in skull more accurately, compared to previous versions because the mechanical properties of the raw materials are in better agreement with those of bone and because FDM 3D-printing enables the replication of bone microstructure with high resolution. The phantom can be fabricated quickly and reproducibly with low-cost 3D printers and commercially available filament. The acoustic properties of the CaCO$_3$-based filament proved stable over long periods of time.
Using the methodology developed in this work, any section of a human skull can be replicated as an anthropomorphic skull phantom, provided X-ray micro-CT images of sufficient spatial resolution are available\,\cite{Kirchner.2022}.

\section*{Data availability}\label{sec:dataavailability}
    Open Data -- Raw and reconstructed volume data, the SEM images of the phantoms, and the 3D printable mesh files and print parameter files are available at \href{https://doi.org/10.5281/zenodo.25324502}{doi:10.5281/zenodo.25324502}, as is the data analysis code. The X-ray micro-CT data set is publicly available\,\cite{Kirchner.2022}. Image reconstruction was performed using the open-source k-Wave toolbox as described.
    
\section*{Acknowledgements}
    The authors would like to thank Heike Kielstein, Institute of Anatomy and Cell Biology, MLU Halle-Wittenberg for the provision of the human skull sample. This work was funded by the German Research Foundation (DFG, Deutsche Forschungsgemeinschaft) under grant number 471755457 and the European Regional Development Fund (EFRE) in cooperation with the Ministry of Science of Saxony-Anhalt under project number ZS/2023/12/183099.

\section*{Credit authorship contribution statement}
Saskia Menzer: Conceptualization (supporting), Methodology (equal), Validation (lead), Writing -- Original Draft (equal), Writing -- Review \& Editing (equal), Visualization (supporting).
Amelie Wüllner: Investigation (supporting), Formal analysis and Data Curation and Visualization -- SEM (lead), Writing -- Original Draft (supporting).
Leonie Lentz: Investigation (supporting), Formal analysis and Data Curation -- material characterization (lead), Writing -- Original Draft (supporting).
Jan Laufer: Methodology (supporting), Resources (equal), Writing -- Review \& Editing (equal), Project administration (supporting), Funding acquisition (supporting).
Thomas Kirchner: Conceptualization (lead), Methodology (equal), Formal analysis (lead), Investigation (lead), Resources (equal), Data Curation -- printing and PAI (lead), Writing -- Original Draft (equal), Writing -- Review \& Editing (equal), Visualization (lead), Supervision (lead), Project administration (lead), Funding acquisition (lead).

\bibliographystyle{elsarticle-num}
\bibliography{Literatur.bib}

\end{document}